\documentclass[aps,twocolumn,longbibliography,nofootinbib]{revtex4-2}

\usepackage[T1]{fontenc}
\usepackage{amsthm}
\theoremstyle{plain}
\newtheorem{theorem}{Theorem}
\newtheorem{lemma}[theorem]{Lemma}

\usepackage{braket}
\usepackage{delarray}
\usepackage{here}
\usepackage{amsmath}
\usepackage{txfonts}
\usepackage{graphicx}
\usepackage{bm}
\usepackage{color}
\usepackage[normalem]{ulem}

\usepackage[colorlinks=true,linkcolor=blue,citecolor=blue,urlcolor=blue]{hyperref}

\newcommand{\fin}{\unskip\nobreak\hfill\(\square\)\par}
\newcommand{\E}{\mathbb E}
\newcommand{\G}{\mathcal N}
\newcommand{\uvec}{\bm u}
\newcommand{\hh}{\bm h}
\newcommand{\ww}{\bm w}
\newcommand{\zz}{\bm z}
\newcommand{\bt}{\bm b_t}
\newcommand{\spinav}[1]{\left\langle #1\right\rangle_{\beta,J}}
\newcommand{\av}[1]{\left\langle #1\right\rangle_{\hh}}
\newcommand{\norm}[1]{\lVert #1\rVert}
\newcommand{\negp}[1]{\bigl(#1\bigr)_{\!-}}
\newcommand{\Ew}{\E_{\ww}}
\newcommand{\Ez}{\E_{\zz}}
\newcommand{\Eh}{\E_{\hh}}
\newcommand{\eps}{\varepsilon}
\newcommand{\loss}{\Eh\av{(R_{12})_-}}
\newcommand{\dmax}{\max_{1\le\ell\le 2k^2}\Delta_\ell(t)}
\newcommand{\FF}[3]{F_{#1}\bigl(#2,#3\bigr)}
\newcommand{\inn}[2]{\bigl(#1,#2\bigr)_{p_t}}
\newcommand{\pair}[2]{p_t(#1)(K^\ell)_{#1#2}}

\newcommand{\xx}{\bm x}
\newcommand{\yy}{\bm y}
\newcommand{\ba}{\bm b_a}
\newcommand{\bv}{\bm b_v}

\newcommand{\Del}{\Delta_\ell(t)}
\newcommand{\bs}{\ba(\sigma)}
\newcommand{\br}{\ba(\tau)}

\newcommand{\q}[1]{q_{12}^{#1}}
\newcommand{\V}{V_{p,p'}}
\newcommand{\sg}{\mathcal N}
\newcommand{\B}{\mathcal B}

\begin{document}
\lefthyphenmin=2
\righthyphenmin=3

\title{Existence of a Spin-Glass Phase in Ising Spin Glasses with Long-Range Interactions in Arbitrary Dimensions}
\author{Manaka Okuyama$^{1,2}$}
\thanks{Corresponding author: Manaka Okuyama\protect\\
  (\href{mailto:manaka.okuyama.d2@tohoku.ac.jp}{\nolinkurl{manaka.okuyama.d2@tohoku.ac.jp}})}
\author{Masayuki Ohzeki$^{1,3,4,5}$}
\affiliation{$^1$Graduate School of Information Sciences, Tohoku University, Sendai 980-8579, Japan}
\affiliation{$^2$School of Computing, Institute of Science Tokyo, Tokyo 152-8551, Japan}
\affiliation{$^3$Department of Physics, Institute of Science Tokyo, Tokyo 152-8551, Japan}
\affiliation{$^4$Research and Education Institute for Semiconductors and Informatics, Kumamoto University, Kumamoto 860-0862, Japan}
\affiliation{$^5$Sigma-i Co., Ltd., Tokyo 108-0075, Japan}

\begin{abstract}
The existence of a finite-temperature spin-glass phase in finite dimensions has long been an open question in statistical physics. 
In this paper, we consider an Ising spin glass with long-range
interactions on $\mathbb{Z}^d$, where the couplings $J_{xy}$
are independent Gaussian random variables with mean zero and
variance $|x-y|^{-\alpha}$.
For every integer $d\geq1$ and every $\alpha$ satisfying
$d<\alpha<2d$, we prove that the model exhibits long-range spin-glass
order in zero external field at all sufficiently low
temperatures. 
Our proof uses a hierarchical decomposition of the lattice into
blocks, inspired by Dyson's analysis of the one-dimensional
Ising ferromagnet.
To control cancellations between block overlaps of opposite signs,
we derive a quantitative upper bound on the expected negative
part of an overlap under a linear Gaussian perturbation.
Whether the droplet picture or the replica symmetry breaking picture
describes the low-temperature phase remains open.

\par\medskip\noindent

\end{abstract}
\date{\today}
\maketitle

\section{Introduction}

Spin-glass models were introduced to explain the unusual magnetic
properties of dilute magnetic alloys.
In a three-dimensional metal, conduction electrons mediate an
indirect exchange interaction between randomly distributed magnetic
impurities.
At large separations $r$, the Ruderman--Kittel--Kasuya--Yosida
(RKKY) interaction~\cite{Ruderman1954,Kasuya1956,Yosida1957} has the asymptotic form
$J(r)\propto\cos(2k_F r)/r^3$, where $k_F$ is the Fermi wave number.
The sign of the interaction oscillates with distance, so ferromagnetic
and antiferromagnetic couplings coexist in the same sample.
To describe the freezing of the impurity spins, Edwards and
Anderson~\cite{Edwards1975} proposed a model with random
exchange couplings.
The state in which the spins are frozen in random orientations
is known as a spin glass.

Much of the subsequent progress in spin-glass theory came from
the study of mean-field models.
For the infinite-range Ising spin glass model introduced by Sherrington
and Kirkpatrick~\cite{Sherrington1975}, Parisi~\cite{Parisi1979} proposed a solution based on
replica symmetry breaking (RSB).
Building on Guerra's interpolation method~\cite{Guerra2003},
Talagrand~\cite{Talagrand2006} proved that Parisi's RSB solution
gives the exact free energy in the thermodynamic limit~\cite{Panchenko2013}.

In finite dimensions, several fundamental questions remain open.
The nearest-neighbor Ising spin glass is widely believed to
exhibit a spin-glass phase at finite temperature in three or
more dimensions but not in two~\cite{mcmillan1984domain,mcmillan1984domain2,bray1984lower,bhatt1988numerical,hartmann2001lower,houdayer2004low,singh1986critical,kawashima1997finite,lukic2004critical}.
However, neither assertion has been proved rigorously.
In three dimensions, there is also a long-standing debate over
whether the droplet picture or the RSB picture describes the
low-temperature phase~\cite{Fisher1986,Fisher1988,SteinNewman2013,Charbonneau2023}.

The power-law decay of the RKKY interaction motivates the study
of Ising spin glasses with long-range interactions.
In these models, the variance of the coupling between two sites
separated by a distance $r$ decays as $r^{-\alpha}$.
Varying the decay exponent $\alpha$ allows one to explore the
limits of mean-field theory in finite dimensions.
In one dimension, for example, the renormalization-group analysis
of Kotliar, Anderson, and Stein~\cite{Kotliar1983} predicts
mean-field critical behavior for $1<\alpha<4/3$ and
non-mean-field critical behavior for $4/3<\alpha<2$.
For general $d$, a spin-glass phase is expected at sufficiently
low temperatures for $d<\alpha<2d$.
Despite extensive theoretical and numerical
studies~\cite{jensen2021nontrivial,franz2026overlap,moore2010ordered,leuzzi2008dilute,katzgraber2003monte,van1983thermodynamic,khanin1979existence},
proving the existence of such a phase throughout this range
has long been an open problem.

Our approach to this problem is inspired by Dyson's analysis
of the one-dimensional Ising ferromagnet~\cite{Dyson1969}.
Using a hierarchical decomposition of the chain into blocks,
Dyson proved that interactions decaying as $r^{-\alpha}$ give
rise to a phase transition at finite temperature for
$1<\alpha<2$.
His method has been extended to other ferromagnetic spin
systems, to higher dimensions, and to systems with quenched
disorder~\cite{kunz1976first,Kolomytsev1979,OkuyamaOhzeki2025,OkuyamaOhzeki2026}.
However, these arguments do not apply directly to spin glasses
with zero-mean couplings.

In this paper, we adapt Dyson's argument to an Ising spin glass
with long-range interactions on $\mathbb{Z}^d$.
The couplings $J_{xy}$ are independent Gaussian random variables
with mean zero and variance $|x-y|^{-\alpha}$.
For every integer $d\ge1$ and every $\alpha$ satisfying
$d<\alpha<2d$, we prove that the model exhibits long-range
spin-glass order in zero external field at all sufficiently
low temperatures.
More precisely, under free boundary conditions, the
disorder-averaged second moment of the overlap between two
independent replicas with the same couplings remains bounded
away from zero in the thermodynamic limit.

In one dimension, our theorem thus establishes long-range spin-glass
order in both the predicted mean-field and non-mean-field regimes.
In three dimensions, it applies to values
of $\alpha$ arbitrarily close to $6$ from below. The endpoint $\alpha=6$ corresponds to the $r^{-6}$ envelope
of the squared RKKY interaction and is excluded from the theorem.

Inspired by Dyson's argument, we decompose the lattice into
a hierarchy of blocks and compare the absolute values of block
overlaps at different scales.
Since the overlap in a block is the average of the overlaps in
its equal-sized subblocks, overlaps of opposite signs can cancel
when the subblocks are merged.
To control these cancellations, we bound the expected negative
part of the product of two block overlaps.
The key observation is that this product can be expressed as
the inner product of two vectors, one for each replica.
In this representation, part of the interaction between the
two blocks acts as a linear Gaussian perturbation.
We can therefore apply a general bound on the expected negative
part of an overlap under a linear Gaussian perturbation
(Lemma~\ref{lem:positivity}).

Lemma~\ref{lem:positivity} also answers a question posed by
Panchenko~\cite{Panchenko2007} in connection with Talagrand's positivity principle.
A linear Gaussian perturbation alone suffices to make the expected
negative part of the overlap arbitrarily small, uniformly in the
dimension of the underlying vector space.

\section{Model and Main Result}\label{sec:model}

Let $d\ge 1$ be an integer. For each positive integer $L$, we place
an Ising spin $\sigma_x=\pm1$ at each site $x$ of the box
$\Lambda_L=\{1,\ldots,L\}^d$.
In zero external field and with free boundary conditions, the
Hamiltonian is
\begin{equation}
 H_{\Lambda_L,J}(\sigma)
 =-\sum_{\{x,y\}\subset\Lambda_L}J_{xy}\sigma_x\sigma_y,
 \label{eq:H}
\end{equation}
where the sum runs over all unordered pairs of distinct sites
in $\Lambda_L$.
The couplings $J_{xy}=J_{yx}$ associated with distinct unordered
pairs are independent Gaussian random variables with
\begin{equation}
 \E[J_{xy}]=0,\qquad
 \operatorname{Var}(J_{xy})=|x-y|^{-\alpha},
 \label{eq:var}
\end{equation}
where $|x-y|$ denotes the Euclidean distance between $x$ and $y$.
The exponent $\alpha$ governs the decay of the variance.
For $\alpha>d$, the sum of the variances of all couplings
incident on $x$ is bounded uniformly in $L$ and $x\in\Lambda_L$.

At inverse temperature $\beta$, the Gibbs measure associated with
the Hamiltonian in Eq.~(\ref{eq:H}) is
\begin{equation}
 G_{\beta,J}(\sigma)
 =\frac{\exp[-\beta H_{\Lambda_L,J}(\sigma)]}
 {\sum_{\sigma'}\exp[-\beta H_{\Lambda_L,J}(\sigma')]}.
 \label{eq:Gibbs}
\end{equation}
For a fixed realization of the couplings $J$, we draw two
replicas $\sigma^1$ and $\sigma^2$ independently from
$G_{\beta,J}$.
Setting $N=L^d$, we define the local overlap $\tau_x$ and
the spin overlap $Q_L$ by
\begin{equation}
 \tau_x=\sigma_x^1\sigma_x^2,\qquad
 Q_L=\frac{1}{N}\sum_{x\in\Lambda_L}\tau_x.
 \label{eq:overlap}
\end{equation}
We denote the thermal average at fixed $J$ by $\spinav{\cdot}$
and the disorder average by $\E$.
For observables depending on two replicas, the thermal average
is taken with respect to the product Gibbs measure
$G_{\beta,J}^{\otimes 2}$.

We say that the model exhibits \emph{long-range spin-glass order}
at inverse temperature $\beta$ if
\begin{equation}
 \liminf_{L\to\infty}\E\spinav{Q_L^2}
 =\liminf_{L\to\infty}\frac{1}{N^2}\sum_{x,y\in\Lambda_L}
    \E\bigl[\spinav{\sigma_x\sigma_y}^{\,2}\bigr]>0.
 \label{eq:order}
\end{equation}
The sum runs over all ordered pairs of sites in $\Lambda_L$,
including those with $x=y$.

Our main result is the following theorem.

\begin{theorem}[Existence of a low-temperature spin-glass phase]
\label{thm:main}
For every $d\ge1$ and every $\alpha\in(d,2d)$, there exists a finite
$\beta_0=\beta_0(d,\alpha)$ such that the model exhibits
long-range spin-glass order for all $\beta\ge\beta_0$.
\end{theorem}

The condition $d<\alpha$ ensures the summability of the
coupling variances, whereas the upper bound $\alpha<2d$
is essential to our argument.
Theorem~\ref{thm:main} gives a lower bound on the second moment
of the overlap. This bound alone does not determine the overlap
distribution or distinguish between the droplet and RSB pictures
of the low-temperature phase.

\section{Proof of Theorem~\ref{thm:main}}\label{sec:proofMain}

To establish the existence of a phase transition in the
one-dimensional Ising ferromagnet with long-range interactions,
Dyson~\cite{Dyson1969} compared the second moment of the
magnetization in a block of length $2^p$ with the corresponding
moments in its two halves.
He bounded the decrease at each step and showed that the sum
of these bounds over all scales is small at sufficiently low
temperatures.

We adapt Dyson's argument by comparing the absolute values of
block overlaps at different scales. Two difficulties arise.

First, overlaps of opposite signs may partially cancel when
blocks are merged. To estimate the resulting loss, we bound the
expected negative part of the product of two block overlaps.
The key observation is that this product is itself an overlap.
In this representation, we can extract a linear Gaussian
perturbation from the couplings between the two blocks.
Lemma~\ref{lem:positivity} below shows that the expected negative
part of the overlap can be made arbitrarily small by increasing
the variance of this perturbation.

This estimate also gives a quantitative answer to a question
raised by Panchenko~\cite{Panchenko2007} in connection with
Talagrand's positivity principle.
In extending this principle to general probability measures,
Panchenko used a Gaussian perturbation containing terms of
every positive degree to suppress negative overlaps.
He asked whether a linear Gaussian perturbation alone would
suffice.

Second, if we double the side length of the blocks at each step,
as in Dyson's argument, the resulting bounds on the expected loss
are not summable. Indeed, Eqs.~(\ref{eq:V}) and~(\ref{eq:step})
below show that, for fixed $\beta$ and sufficiently large $p$,
the bound for the step from level $p$ to level $p+1$ is comparable
to the $p$th term of the divergent series
\[
 \sum_{p=1}^{\infty}
 \left(\frac{\log p}{p}\right)^{1/16}.
\]
This estimate therefore yields no positive lower bound on the
second moment of the overlap in the thermodynamic limit.
To overcome this difficulty, we choose a sequence of levels
such that a lower bound on the logarithm of the perturbation
variance grows geometrically with the number of steps.
As shown in Eqs.~(\ref{eq:growth}) and~(\ref{eq:sum}), the
resulting bounds are summable, and their sum tends to zero
as the temperature decreases to zero, uniformly in the volume.

We begin by stating the bound on the expected negative part
of the overlap.

\begin{lemma}[Bound on the negative part of the overlap]\label{lem:positivity}
Let $\sigma$ range over a finite set of configurations.
For each $\sigma$, let $\nu(\sigma)>0$ and let
$\bm u(\sigma)\in\mathbb R^D$ satisfy $\norm{\bm u(\sigma)}\le1$.
Let $\bm h\sim\sg(\bm0,VI_D)$ with $V\ge e^e$.
Conditional on $\bm h$, let $\sigma^1$ and $\sigma^2$ be
independent samples from the probability measure
\begin{equation}
 G_{\bm h}(\sigma)=
 \frac{\nu(\sigma)\exp[\bm h\cdot\bm u(\sigma)]}
 {\sum_{\sigma'}\nu(\sigma')\exp[\bm h\cdot\bm u(\sigma')]}.
\label{eq:tilt}
\end{equation}
Denote expectation with respect to $G_{\bm h}^{\otimes 2}$
by $\langle\cdot\rangle_{\bm h}$ and expectation over $\bm h$
by $\E_{\bm h}$. Then, with $x_-=\max\{-x,0\}$, we have
\begin{equation}
 \E_{\bm h}\left\langle
  \bigl(\bm u(\sigma^1)\cdot\bm u(\sigma^2)\bigr)_-
 \right\rangle_{\bm h}
 \le \frac8{\sqrt3}\left(\frac{\log\log V}{\log V}\right)^{1/8}.
 \label{eq:lemma}
\end{equation}
This bound is uniform in the dimension $D$, the number of
configurations, and the weights $\nu$.
\end{lemma}
The proof of Lemma~\ref{lem:positivity} is given in Sect.~\ref{sec:positivityProof}.

\subsection{Block overlaps}

We embed $\Lambda_L$ in the smallest dyadic box $\Lambda_{2^P}$
containing it, where
\[
P=\lceil\log_2 L\rceil.
\]
We extend $\tau_x$ by zero outside $\Lambda_L$. This convention
introduces no additional spins or couplings.
For $0\le p\le P$, let $\B_p$ be the partition of $\Lambda_{2^P}$
into dyadic cubes of side length $2^p$. The overlap in a block
$A\in\B_p$ is defined by
\begin{equation}
 \q{A}=\frac1{2^{dp}}\sum_{x\in A\cap\Lambda_L}\tau_x
 \qquad(A\in\B_p).
 \label{eq:block}
\end{equation}
We normalize by the full volume $2^{dp}$ of $A$ even when
$A$ extends beyond $\Lambda_L$.

Fix two levels $0\le p<p'\le P$, not necessarily consecutive.
Each block $B\in\B_{p'}$ is the disjoint union of $2^{d(p'-p)}$
blocks in $\B_p$. By Eq.~(\ref{eq:block}), the overlap in $B$
is the average of the overlaps in these subblocks,
\begin{equation}
 \q{B}=\frac{1}{2^{d(p'-p)}}
 \sum_{\substack{A\in\B_p\\ A\subset B}}\q{A}.
 \label{eq:mean}
\end{equation}

Let $A,C\in\B_p$ be distinct subblocks of $B\in\B_{p'}$.
We first assume that both intersect $\Lambda_L$.
In what follows, $x$ and $y$ range over $A\cap\Lambda_L$ and $C\cap\Lambda_L$, respectively.
Since $A$ and $C$ lie in
the same block of side length $2^{p'}$, we have
$|x-y|\le\sqrt d\,2^{p'}$. Hence, by Eq.~(\ref{eq:var}),
\begin{equation}
 \operatorname{Var}(J_{xy})=|x-y|^{-\alpha}
 \ge (\sqrt d\,2^{p'})^{-\alpha}
 =d^{-\alpha/2}2^{-\alpha p'}.
\label{eq:commonVar}
\end{equation}
We use this lower bound to split off a Gaussian component of the
same variance from each coupling between $A$ and $C$. Write
\begin{equation}
 \begin{aligned}
 J_{xy}&=g_{xy}+\widetilde J_{xy},\\
 g_{xy}&\sim\sg\!\left(0,d^{-\alpha/2}2^{-\alpha p'}\right),\\
 \widetilde J_{xy}&\sim\sg\!\left(0,|x-y|^{-\alpha}
                     -d^{-\alpha/2}2^{-\alpha p'}\right).
 \end{aligned}
 \label{eq:split}
\end{equation}
We take all the variables $g_{xy}$ and $\widetilde J_{xy}$ to be
mutually independent and independent of the remaining couplings.
Since the two variances in Eq.~(\ref{eq:split}) add up to
$|x-y|^{-\alpha}$, this decomposition preserves the joint law
of the couplings.

We now fix all components of the disorder except $\{g_{xy}\}$.
Substituting Eq.~(\ref{eq:split}) into Eq.~(\ref{eq:H}), we write
\begin{equation}
\begin{gathered}
 H_{\Lambda_L,J}(\sigma)
 =H^{(0)}(\sigma)-\sum_{x,y}g_{xy}\sigma_x\sigma_y,\\
 \nu(\sigma)=e^{-\beta H^{(0)}(\sigma)}.
\end{gathered}
\label{eq:blockHam}
\end{equation}
Here $H^{(0)}$ contains the terms involving $\widetilde J_{xy}$
and all interactions other than those between $A$ and $C$.
In particular, the weights $\nu$ are independent of $\{g_{xy}\}$.

Let $b=2^{dp}$ be the volume of each subblock. Define the vectors
$\bm u(\sigma)$ and $\bm h$ by their components
\begin{equation}
 u_{xy}(\sigma)=\frac{\sigma_x\sigma_y}{b},\qquad
 h_{xy}=\beta b\,g_{xy}.
\label{eq:field}
\end{equation}
The vector $\bm u(\sigma)$ has at most $b^2$ components, each of
absolute value $1/b$, so $\norm{\bm u(\sigma)}\le1$.
By Eqs.~(\ref{eq:overlap}), (\ref{eq:block}), and~(\ref{eq:field}),
we have
\begin{align}
 \bm h\cdot\bm u(\sigma)
 &=\beta\sum_{x,y}g_{xy}\sigma_x\sigma_y,\notag\\
 \bm u(\sigma^1)\cdot\bm u(\sigma^2)
 &=\frac1{b^2}\sum_{x,y}\tau_x\tau_y\notag\\
 &=\left(\frac1b\sum_x\tau_x\right)\left(\frac1b\sum_y\tau_y\right)
 =\q{A}\q{C}.
 \label{eq:product}
\end{align}
The first identity and Eq.~(\ref{eq:blockHam}) put the Gibbs
measure in the form of Eq.~(\ref{eq:tilt}). By the second
identity, the overlap in Lemma~\ref{lem:positivity} is $\q{A}\q{C}$.
By Eqs.~(\ref{eq:split}) and~(\ref{eq:field}), the components of
$\bm h$ are independent centered Gaussian random variables with
common variance
\begin{equation}
 \V=\beta^2 b^2 d^{-\alpha/2}2^{-\alpha p'}
    =\beta^2 d^{-\alpha/2}\,2^{2dp-\alpha p'}.
 \label{eq:V}
\end{equation}
For $\V\ge e^e$, we apply Lemma~\ref{lem:positivity} with
$V=\V$ and then average over the remaining disorder to obtain
\begin{equation}
 \E\spinav{(\q{A}\q{C})_-}
 \le\frac8{\sqrt3}\left(\frac{\log\log\V}{\log\V}\right)^{1/8}.
 \label{eq:pair}
\end{equation}
If either block is disjoint from $\Lambda_L$, the left-hand side
vanishes. We use the decomposition in Eq.~(\ref{eq:split})
separately for each pair of blocks. The estimate requires neither
independence between blocks nor monotonicity of correlations.

\subsection{Cancellation between blocks}

Assume that $\V\ge e^e$ and fix $B\in\B_{p'}$.
We write $\sum_A$ for the sum over all subblocks $A\in\B_p$ of
$B$ and $\sum_{A,C}$ for the sum over all ordered pairs of such
subblocks.

By Eq.~(\ref{eq:mean}) and the triangle inequality, $|\q{B}|$
is at most the average of $|\q{A}|$ over the subblocks of $B$.
The difference measures the loss due to cancellation.
Using $(s-t)^2\le s^2-t^2$ for $s\ge t\ge0$ and expanding
the squares, we obtain
\begin{equation}
 \begin{aligned}
 & \left(\frac{1}{2^{d(p'-p)}}\sum_A|\q{A}|-|\q{B}|\right)^2\\
 &\quad\le \left(\frac{1}{2^{d(p'-p)}}\sum_A|\q{A}|\right)^2
             -\bigl(\q{B}\bigr)^2\\
 &\quad= \frac{1}{2^{2d(p'-p)}}\sum_{A,C}
         \bigl(|\q{A}\q{C}|-\q{A}\q{C}\bigr)\\
 &\quad= \frac{2}{2^{2d(p'-p)}}\sum_{A,C}
         \bigl(\q{A}\q{C}\bigr)_- .
 \end{aligned}
 \label{eq:loss}
\end{equation}
The last equality follows from $|z|-z=2z_-$.

We now take the thermal and disorder averages.
The terms with $A=C$ vanish, and Eq.~(\ref{eq:pair}) applies to
each of the remaining terms. Since there are at most
$2^{2d(p'-p)}$ such terms, the Cauchy--Schwarz inequality gives
\begin{equation}
\begin{aligned}
 & 0\le \E\spinav{\frac{1}{2^{d(p'-p)}}\sum_A|\q{A}|-|\q{B}|}\\
 &\qquad \le\frac{4}{3^{1/4}}\left(\frac{\log\log\V}{\log\V}\right)^{1/16}.
\end{aligned}
 \label{eq:local}
\end{equation}

To compare the two scales over the entire volume, set
\begin{equation}
 \Phi_p=\frac{2^{dp}}{N}\sum_{A\in\B_p}\E\spinav{|\q{A}|}.
\label{eq:blockF}
\end{equation}
At level $0$, each site $x\in\Lambda_L$ contributes $|\tau_x|=1$.
At level $P$, there is only one block, with overlap
$\q{\Lambda_{2^P}}=NQ_L/2^{dP}$. Thus,
\begin{equation}
 \Phi_0=1,\qquad \Phi_P=\E\spinav{|Q_L|}.
 \label{eq:ends}
\end{equation}
We group the terms in $\Phi_p$ by the blocks $B\in\B_{p'}$
and apply Eq.~(\ref{eq:local}) to each $B$. This gives
\begin{align}
 \Phi_p-\Phi_{p'}
 &=\frac{2^{dp'}}{N}\sum_{B\in\B_{p'}}
 \E\spinav{\frac{1}{2^{d(p'-p)}}\sum_{\substack{A\in\B_p\\ A\subset B}}|\q{A}|-|\q{B}|}
 \notag\\
 &\le \frac{2^{dP}}N\,\frac4{3^{1/4}}
     \left(\frac{\log\log\V}{\log\V}\right)^{1/16}.
 \label{eq:step}
\end{align}
Here we used $|\B_{p'}|=2^{d(P-p')}$.
Since $2^P<2L$, the factor $2^{dP}/N$ is bounded by $2^d$
uniformly in $L$.

\subsection{Choice of scales}

For $p'=p+1$, $\log V_{p,p+1}$ grows linearly in $p$ by
Eq.~(\ref{eq:V}). The bound in Eq.~(\ref{eq:step}) is then of
order $(\log p/p)^{1/16}$ and is not summable.
We choose a sequence of levels $p_j$ for which
$\log V_{p_j,p_{j+1}}$ admits a lower bound that grows
geometrically in $j$.

To make the dependence on the gap $p'-p$ explicit, we rewrite
Eq.~(\ref{eq:V}) as
\begin{equation}
 \begin{aligned}
 \log\V&=T_p-\alpha(p'-p)\log 2,\\
 T_p&=2\log\beta-\frac{\alpha}{2}\log d+(2d-\alpha)p\log 2.
 \end{aligned}
 \label{eq:T}
\end{equation}
Since $\alpha<2d$, $T_p$ increases with $p$.
We henceforth take $\beta$ large enough that
$T_0\ge\max\{2e,4\alpha\log2\}$.

We choose the gap $p'-p$ as large as possible subject to
$\log\V\ge T_p/2$ and $p'\le P$. Thus, starting from $p_0=0$,
we set
\begin{equation}
 p_{j+1}=\min\left\{P,\ p_j+
  \left\lfloor\frac{T_{p_j}}{2\alpha\log2}\right\rfloor\right\}.
 \label{eq:jump}
\end{equation}
Let $j_*$ be the smallest index such that $p_{j_*}=P$.
The lower bound on $T_0$ ensures that the sequence is strictly
increasing until it reaches $P$. For $0\le j<j_*$,
Eqs.~(\ref{eq:T}) and~(\ref{eq:jump}) give
\begin{equation}
\begin{aligned}
 \log V_{p_j,p_{j+1}}
 &=T_{p_j}-\alpha(p_{j+1}-p_j)\log2\\
 &\ge T_{p_j}-\frac{T_{p_j}}2
 =\frac{T_{p_j}}2\ge e .
\end{aligned}
\label{eq:varianceFloor}
\end{equation}
Thus $V_{p_j,p_{j+1}}\ge e^e$, and Eq.~(\ref{eq:pair}) applies
at every step.

If $p_{j+1}<P$, the minimum in Eq.~(\ref{eq:jump}) is attained
by the second term. Since $T_{p_j}/(2\alpha\log 2)\ge2$, we can
use $\lfloor x\rfloor\ge x/2$ for $x\ge2$ to obtain
\begin{equation}
\begin{aligned}
 T_{p_{j+1}}
 &=T_{p_j}+(2d-\alpha)(p_{j+1}-p_j)\log2\\
 &\ge T_{p_j}+(2d-\alpha)\frac{T_{p_j}}{4\alpha\log2}\log2\\
 &=\left(1+\frac{2d-\alpha}{4\alpha}\right)T_{p_j}.
\end{aligned}
\label{eq:Tgrowth}
\end{equation}
Set $\gamma=1+(2d-\alpha)/(4\alpha)>1$.
Iterating Eq.~(\ref{eq:Tgrowth}) gives $T_{p_j}\ge T_0\gamma^j$
for $0\le j<j_*$. Combining this with Eq.~(\ref{eq:varianceFloor}),
we obtain
\begin{equation}
 \log V_{p_j,p_{j+1}}\ge \frac{T_{p_j}}2
 \ge \frac{T_0}2\,\gamma^j\qquad(0\le j<j_*).
 \label{eq:growth}
\end{equation}
This estimate also holds at the last step, since shortening the
gap to reach $P$ can only increase $\log V_{p_j,p_{j+1}}$.
At the endpoint $\alpha=2d$, $T_p$ is constant, and this argument
no longer yields geometric growth.

We sum Eq.~(\ref{eq:step}) along the sequence of levels chosen
above. By Eq.~(\ref{eq:ends}), the left-hand side telescopes to
$1-\E\spinav{|Q_L|}$. Since $(\log z)/z$ is nonincreasing for
$z\ge e$, we may replace $z=\log V_{p_j,p_{j+1}}$ on the
right-hand side by its lower bound in Eq.~(\ref{eq:growth}).
Using $2^{dP}/N\le2^d$ and extending the sum to infinity, we obtain
\begin{align}
 1-\E\spinav{|Q_L|}
 &=\sum_{j=0}^{j_*-1}\bigl(\Phi_{p_j}-\Phi_{p_{j+1}}\bigr)\notag\\
 &\le\frac{2^{d+2}}{3^{1/4}}\sum_{j=0}^{\infty}
 \left(\frac{\log(T_0/2)+j\log\gamma}{(T_0/2)\gamma^j}\right)^{1/16}
 \notag\\
 &\le C_{d,\alpha}\left(\frac{\log T_0}{T_0}\right)^{1/16}.
 \label{eq:sum}
\end{align}
For the last inequality, we used
$\log(T_0/2)+j\log\gamma\le(\log T_0)(1+j\log\gamma)$.
Since $\gamma>1$, the series
$\sum_{j\ge0}(1+j\log\gamma)^{1/16}\gamma^{-j/16}$ converges.
We may take $C_{d,\alpha}$ to be $2^{d+2+1/16}/3^{1/4}$ times
the sum of this series. In particular, $C_{d,\alpha}$ is
independent of $L$ and $\beta$. For $L=1$, the left-hand side
of Eq.~(\ref{eq:sum}) vanishes.

Averaging $1-Q_L^2\le2(1-|Q_L|)$ over the spins and the disorder
and using Eq.~(\ref{eq:sum}), we obtain
\begin{equation}
\begin{gathered}
 \inf_{L\ge1}\E\spinav{Q_L^2}\ge
 1-2C_{d,\alpha}\left(\frac{\log T_0}{T_0}\right)^{1/16},\\
 T_0=2\log\beta-\frac{\alpha}{2}\log d.
\end{gathered}
 \label{eq:final}
\end{equation}
As $\beta\to\infty$, $T_0\to\infty$, and the right-hand side of
Eq.~(\ref{eq:final}) tends to $1$. Hence there exists a finite
$\beta_0=\beta_0(d,\alpha)$ such that Eq.~(\ref{eq:order}) holds
for all $\beta\ge\beta_0$. This proves Theorem~\ref{thm:main}.\fin

\section{Proof of Lemma~\ref{lem:positivity}}\label{sec:positivityProof}

We adopt the notation of Lemma~\ref{lem:positivity}.
Let $\hh\sim\G(\bm0,VI_D)$ with $V\ge e^e$.
Recall that the Gibbs measure and the corresponding thermal
average are given by
\begin{equation}
 G_{\hh}(\sigma)=\frac{\nu(\sigma)e^{\hh\cdot\uvec(\sigma)}}
 {\sum_\tau\nu(\tau)e^{\hh\cdot\uvec(\tau)}},\qquad
 \av{f}=\sum_\sigma G_{\hh}(\sigma)f(\sigma).
 \label{eq:GaussianGibbs}
\end{equation}
For fixed $\hh$, let $\sigma^1$ and $\sigma^2$ be two independent
replicas drawn from $G_{\hh}$.
We use the same notation $\av{\cdot}$ for the expectation with
respect to the product measure $G_{\hh}^{\otimes 2}$.
Writing $\uvec^{(i)}=\uvec(\sigma^i)$ for $i=1,2$, we define
the overlap by $R_{12}=\uvec^{(1)}\cdot\uvec^{(2)}$.
We also write $x_-=\max\{-x,0\}$ and $x_+=\max\{x,0\}$.

The negative part of the inner product of two vectors is at most
one quarter of their squared distance (see Eq.~(\ref{eq:dirichlet})
below). We iterate a conditional averaging operator to reduce
the mean squared distance and estimate the error at each step.

Fix $0<t<V$ and decompose the Gaussian field as $\hh=\ww+\zz$,
where $\ww\sim\G(\bm0,tI_D)$ and $\zz\sim\G(\bm0,(V-t)I_D)$
are independent.
For fixed $\ww$, define a probability distribution $p_t$ and
a transition kernel $K$ by
\begin{equation}
 p_t(\sigma)=\Ez G_{\hh}(\sigma),\qquad
 p_t(\sigma)K_{\sigma\tau}=\Ez[G_{\hh}(\sigma)G_{\hh}(\tau)].
 \label{eq:kernel}
\end{equation}
Here $K_{\sigma\tau}$ is the conditional probability that
$\sigma^2=\tau$ given $\ww$ and $\sigma^1=\sigma$.
Since all the weights $\nu(\sigma)$ are strictly positive,
so are $p_t(\sigma)$ and $K_{\sigma\tau}$. Summing the second
identity in Eq.~(\ref{eq:kernel}) over $\tau$ gives
$\sum_\tau K_{\sigma\tau}=1$. Its symmetry in $\sigma$ and $\tau$
shows that $K$ is reversible with respect to $p_t$.
In particular, $p_tK=p_t$.

For a vector-valued function $\bm f$, we write
$(K\bm f)(\sigma)=\sum_\tau K_{\sigma\tau}\bm f(\tau)$.
The error after one application of $K$ to $\uvec$ is
\begin{equation}
 \bt=\uvec-K\uvec.
 \label{eq:b}
\end{equation}
To estimate the accumulated error, consider the stationary
Markov chain with transition kernel $K$ and initial distribution
$p_t$.
For each positive integer $\ell$, define
\begin{equation}
 \Delta_\ell(t)
 =
 \mathbb E_{\bm w}
 \sum_{\sigma,\tau}
 p_t(\sigma)
 (K^\ell)_{\sigma\tau}
 \left(
 \bm b_t(\sigma)\cdot\bm b_t(\tau)
 \right)_-.
 \label{eq:Delta}
\end{equation}
Thus $\Delta_\ell(t)$ is the expected negative part of the inner
product of the errors at times $0$ and $\ell$, where the expectation
is over both the chain and $\ww$.

Lemma~\ref{lem:iteration} bounds $\loss$ in terms of the
$\Delta_\ell(t)$. Lemma~\ref{lem:uniform} gives a single choice
of $t$ for which all the $\Delta_\ell(t)$ are small.

\begin{lemma}\label{lem:iteration}
For every $0<t<V$ and every real $k\ge1$,
\begin{equation}
 \loss\le\frac2k+\frac32 k^3\dmax.
 \label{eq:main}
\end{equation}
Here the maximum is taken over positive integers $\ell$.
\end{lemma}

\begin{lemma}\label{lem:uniform}
Let $\eps=(\log\log V)/\log V$.
There exists $t\in(0,V-\sqrt V]$ such that
\begin{equation}
 \Delta_\ell(t)\le 4\sqrt\eps
 \label{eq:C}
\end{equation}
for all positive integers $\ell$.
\end{lemma}

Choose $t$ as in Lemma~\ref{lem:uniform}. For every real $k\ge1$,
Eqs.~(\ref{eq:main}) and~(\ref{eq:C}) give
\begin{equation}
 \E_{\hh}\av{(R_{12})_-}
 \le\frac2k+\frac32 k^3\max_{1\le\ell\le2k^2}\Del
 \le\frac2k+6k^3\sqrt\eps.
 \label{eq:kBound}
\end{equation}
The right-hand side of Eq.~(\ref{eq:kBound}) is minimized
over $k>0$ at $k_*=\eps^{-1/8}/\sqrt3$.
If $k_*\ge1$, setting $k=k_*$ yields the upper bound
$8\eps^{1/8}/\sqrt3$.
If $k_*<1$, the same bound follows from $|R_{12}|\le1$,
since $8\eps^{1/8}/\sqrt3>1$.
Consequently,
\[
 \E_{\hh}\av{(R_{12})_-}
 \le\min\left\{1,\frac8{\sqrt3}
 \left(\frac{\log\log V}{\log V}\right)^{1/8}\right\}.
\]
This proves Lemma~\ref{lem:positivity}.\fin

\section{Proof of Lemma~\ref{lem:iteration}}

Fix $0<t<V$ and let $K$ be the transition kernel defined in
Eq.~(\ref{eq:kernel}). To express $\loss$ and $\Delta_\ell(t)$
in a common form, we introduce the following functional.
For each positive integer $\ell$ and each pair of bounded
vector-valued functions $\bm f$ and $\bm g$ on the configuration
space, set
\begin{equation}
 \FF{\ell}{\bm f}{\bm g}
 =\Ew\sum_{\sigma,\tau}\pair{\sigma}{\tau}
   \negp{\bm f(\sigma)\cdot\bm g(\tau)}.
 \label{eq:F}
\end{equation}
Both $\bm f$ and $\bm g$ may depend on $\ww$.
By Eq.~(\ref{eq:kernel}), $p_t(\sigma)K_{\sigma\tau}$ is the
conditional probability that $\sigma^1=\sigma$ and
$\sigma^2=\tau$ given $\ww$. Together with Eq.~(\ref{eq:Delta}),
this gives
\begin{equation}
 \FF1{\uvec}{\uvec}=\loss,\qquad
 \FF{\ell}{\bt}{\bt}=\Delta_\ell(t).
\label{eq:Fid}
\end{equation}

The convexity of $x\mapsto x_-$ and the reversibility of $K$
imply that
\begin{equation}
 \FF{\ell}{K\bm f}{\bm g}\le\FF{\ell+1}{\bm f}{\bm g},
 \qquad
 \FF{\ell}{\bm f}{K\bm g}\le\FF{\ell+1}{\bm f}{\bm g}.
 \label{eq:move}
\end{equation}
To prove the second bound, we use Jensen's inequality in the form
\[
 \negp{\bm f(\sigma)\cdot(K\bm g)(\tau)}
 \le\sum_\xi K_{\tau\xi}\negp{\bm f(\sigma)\cdot\bm g(\xi)}.
\]
We multiply by $\pair{\sigma}{\tau}$ and sum over $\sigma$ and
$\tau$. Summing first over $\tau$ gives
$\sum_\tau(K^\ell)_{\sigma\tau}K_{\tau\xi}=(K^{\ell+1})_{\sigma\xi}$.
Averaging over $\ww$ yields the second bound in Eq.~(\ref{eq:move}).

For the first bound, we apply Jensen's inequality to $K\bm f$
and use the detailed balance relation
$p_t(\sigma)K_{\sigma\xi}=p_t(\xi)K_{\xi\sigma}$, which follows
from Eq.~(\ref{eq:kernel}). In this case, the sum over $\sigma$
takes the form
\[
 \sum_\sigma p_t(\sigma)K_{\sigma\xi}(K^\ell)_{\sigma\tau}
 =p_t(\xi)\sum_\sigma K_{\xi\sigma}(K^\ell)_{\sigma\tau}
 =p_t(\xi)(K^{\ell+1})_{\xi\tau}.
\]
Reversing each path of length $\ell$ shows that detailed balance
also holds for $K^\ell$. Hence $F_\ell$ is symmetric under
interchange of its arguments. More precisely,
\begin{equation}
 p_t(\sigma)(K^\ell)_{\sigma\tau}=p_t(\tau)(K^\ell)_{\tau\sigma},
 \qquad \FF{\ell}{\bm f}{\bm g}=\FF{\ell}{\bm g}{\bm f}.
 \label{eq:reversible}
\end{equation}

By Eq.~(\ref{eq:b}), $\uvec=K\uvec+\bt$.
Substituting this decomposition into the first argument of
$F_1(\uvec,\uvec)$ and using the subadditivity of the negative
part, we obtain
\begin{equation}
\begin{aligned}
F_1(\bm u,\bm u)
&=F_1(K\bm u+\bm b_t,\bm u)\\
&\le F_1(K\bm u,\bm u)
+F_1(\bm b_t,\bm u).
\end{aligned}
\label{eq:iterateLeft}
\end{equation}
Applying the same decomposition to the second argument of
$F_1(K\uvec,\uvec)$ gives
\begin{equation}
\begin{aligned}
F_1(K\bm u,\bm u)
&=F_1(K\bm u,K\bm u+\bm b_t)\\
&\le F_1(K\bm u,K\bm u)
+F_1(K\bm u,\bm b_t).
\end{aligned}
\label{eq:iterateRight}
\end{equation}
For the last term, Eq.~(\ref{eq:move}) and the symmetry of
$F_2$ give
\begin{equation}
\begin{aligned}
F_1(K\bm u,\bm b_t)
&\le F_2(\bm u,\bm b_t)\\
&=F_2(\bm b_t,\bm u).
\end{aligned}
\label{eq:iterateTransfer}
\end{equation}
Combining Eqs.~(\ref{eq:iterateLeft})--(\ref{eq:iterateTransfer})
with Eq.~(\ref{eq:Fid}), we obtain
\begin{equation}
\begin{aligned}
&\mathbb E_{\bm h}\langle(R_{12})_-\rangle_{\bm h}= F_1(\bm u,\bm u)\\
&\quad\le{}
F_1(K\bm u,K\bm u)+F_1(\bm b_t,\bm u)+F_2(\bm b_t,\bm u).
\end{aligned}
\label{eq:iterateOnce}
\end{equation}

More generally, for any integer $j\ge0$, we have
$K^j\uvec=K^{j+1}\uvec+K^j\bt$. Applying this decomposition
to the two arguments of $F_1(K^j\uvec,K^j\uvec)$ in turn gives
the mixed terms $F_1(K^j\bt,K^j\uvec)$ and
$F_1(K^{j+1}\uvec,K^j\bt)$.
We apply Eq.~(\ref{eq:move}) $2j$ times to the first term and
$2j+1$ times to the second, then use Eq.~(\ref{eq:reversible})
to interchange the arguments in the latter. This yields
\begin{equation}
\begin{aligned}
F_1(K^j\bm u,K^j\bm u)&\le F_1(K^{j+1}\bm u,K^{j+1}\bm u)\\
&\quad+F_{2j+1}(\bm b_t,\bm u)
+F_{2j+2}(\bm b_t,\bm u).
\end{aligned}
\label{eq:iterateGeneral}
\end{equation}
We sum Eq.~(\ref{eq:iterateGeneral}) over $j=0,\ldots,m-1$.
The terms involving consecutive powers of $K$ telescope, and
Eq.~(\ref{eq:Fid}) gives
\begin{equation}
 \loss\le
\FF1{K^m\uvec}{K^m\uvec}
 +\sum_{\ell=1}^{2m}\FF{\ell}{\bt}{\uvec}  .
 \label{eq:two}
\end{equation}

We bound the first term in Eq.~(\ref{eq:two}) by a spectral
estimate and treat the mixed terms $\FF{\ell}{\bt}{\uvec}$
separately. The following two lemmas are proved in
Sects.~\ref{sec:proof} and~\ref{sec:error}, respectively.

\begin{lemma}\label{lem:smoothing}
For every integer $m\ge0$,
\begin{equation}
 \FF1{K^m\uvec}{K^m\uvec}\le\frac{1}{2(m+1)} .
 \label{eq:smooth}
\end{equation}
\end{lemma}

\begin{lemma}\label{lem:error}
For all integers $1\le\ell\le n$,
\begin{equation}
 \FF{\ell}{\bt}{\uvec}
 \le \sum_{i=\ell}^{n-1}\Delta_i(t)
       +\sqrt{\Delta_{2n}(t)+\frac1{(n+1)^2}} .
 \label{eq:error}
\end{equation}
The sum is understood to be zero if $\ell=n$.
\end{lemma}

To complete the proof of Lemma~\ref{lem:iteration}, we choose
$m$ and $n$ so that $1/(m+1)$ and $m/(n+1)$ are of the same
order. For $k\ge1$, set
\begin{equation}
 m=\lfloor k/2\rfloor,\qquad n=\lfloor k^2\rfloor,\qquad
 \delta=\dmax.
\label{eq:parameters}
\end{equation}
Since $2m\le k\le k^2$ and $2m$ is an integer, we have
$2m\le n$. Thus Eq.~(\ref{eq:error}) applies to every term
in the sum in Eq.~(\ref{eq:two}). Moreover, $2n\le2k^2$, so
all the $\Delta_i(t)$ appearing in Eq.~(\ref{eq:error}),
including $\Delta_{2n}(t)$, are bounded by $\delta$.
It follows that
\begin{equation}
\begin{aligned}
 \FF{\ell}{\bt}{\uvec}
 &\le(n-\ell)\delta+\sqrt{\delta+(n+1)^{-2}}\\
 &\le(n-1)\delta+\frac1{n+1}+\frac{n+1}{2}\delta\\
 &\le\frac1{n+1}+\frac32 n\delta .
\end{aligned}
\label{eq:singleError}
\end{equation}
In the second inequality we used
$\sqrt{a^2+x}\le a+x/(2a)$ with $a=1/(n+1)$ and $x=\delta$.

Substituting Eqs.~(\ref{eq:smooth}) and~(\ref{eq:singleError})
into Eq.~(\ref{eq:two}) and using $m+1>k/2$, $2m\le k$, and
$n\le k^2<n+1$, we obtain
\[
 \loss
 \le \frac1{2(m+1)}+\frac{2m}{n+1}+3mn\delta
 \le \frac1k+\frac1k+\frac32 k^3\delta .
\]
By the definition of $\delta$, this is Eq.~(\ref{eq:main}).\fin

\subsection{A spectral bound}\label{sec:proof}

We prove Lemma~\ref{lem:smoothing} by applying the spectral
theorem to $K$. For fixed $\ww$, define the weighted inner
product of two vector-valued functions by
\begin{equation}
 \inn{\bm f}{\bm g}=\sum_\sigma p_t(\sigma)\bm f(\sigma)\cdot\bm g(\sigma).
\label{eq:inner}
\end{equation}
By Eq.~(\ref{eq:reversible}) with $\ell=1$, $K$ is self-adjoint
with respect to this inner product. Using Eq.~(\ref{eq:kernel})
and applying Jensen's inequality to the thermal average in
Eq.~(\ref{eq:GaussianGibbs}), we obtain
\begin{equation}
 \begin{aligned}
 0\le\inn{\bm f}{K\bm f}
 &=\Ez\norm{\av{\bm f}}^2\le\Ez\av{\norm{\bm f}^2}\\
 &=\sum_\sigma\Ez[G_{\hh}(\sigma)]\norm{\bm f(\sigma)}^2
 =\inn{\bm f}{\bm f}.
 \end{aligned}
\label{eq:contraction}
\end{equation}
Thus the spectrum of $K$ is contained in $[0,1]$.

Set $\bm f=K^m\uvec$. Applying the inequality
$4(\bm x\cdot\bm y)_-\le\norm{\bm x-\bm y}^2$ in the definition
of $\FF1{\bm f}{\bm f}$ gives
\begin{equation}
\begin{aligned}
 4\FF1{\bm f}{\bm f}
 &\le\Ew\sum_{\sigma,\tau}p_t(\sigma)K_{\sigma\tau}
           \norm{\bm f(\sigma)-\bm f(\tau)}^2\\
 &=2\Ew\inn{\bm f}{(I-K)\bm f}\\
 &=2\Ew\inn{\uvec}{K^{2m}(I-K)\uvec}.
\end{aligned}
\label{eq:dirichlet}
\end{equation}
The first equality follows by expanding the squared norm and
using the fact that both marginals of $p_t(\sigma)K_{\sigma\tau}$
are $p_t$. The second follows from the self-adjointness of $K$.

Since $\norm{\uvec(\sigma)}\le1$ for every $\sigma$, we have
$\inn{\uvec}{\uvec}\le1$. The spectral theorem applied to
$K^{2m}(I-K)$ in Eq.~(\ref{eq:dirichlet}) therefore gives
\begin{equation}
 4\FF1{\bm f}{\bm f}\le2\max_{0\le\lambda\le1}\lambda^{2m}(1-\lambda).
\label{eq:spectralBound}
\end{equation}
For every integer $q\ge0$ and every $\lambda\in[0,1]$,
\begin{equation}
 \lambda^q(1-\lambda)\le\frac1{q+1}.
 \label{eq:eigen}
\end{equation}
Indeed, multiplying $(q+1)\lambda^q\le\sum_{j=0}^q\lambda^j$
by $1-\lambda$ gives
$(q+1)\lambda^q(1-\lambda)\le1-\lambda^{q+1}\le1$.
Taking $q=2m$ in Eq.~(\ref{eq:eigen}) and using
Eq.~(\ref{eq:spectralBound}), we obtain
$\FF1{\bm f}{\bm f}\le1/[2(2m+1)]\le1/[2(m+1)]$.
This proves Lemma~\ref{lem:smoothing}.\fin

\subsection{A bound on \texorpdfstring{$F_\ell(\bt,\uvec)$}{F\_ell(b\_t, u)}}
\label{sec:error}

To prove Lemma~\ref{lem:error}, we substitute $\uvec=\bt+K\uvec$
into the second argument of $\FF{i}{\bt}{\uvec}$.
By the subadditivity of the negative part and
Eqs.~(\ref{eq:Fid}) and~(\ref{eq:move}),
\begin{equation}
 \FF{i}{\bt}{\uvec}
 \le\Delta_i(t)+\FF{i+1}{\bt}{\uvec}.
\label{eq:oneStep}
\end{equation}
Iterating Eq.~(\ref{eq:oneStep}) from $i=\ell$ to $i=n-1$ gives
\begin{equation}
 \FF{\ell}{\bt}{\uvec}
 \le \sum_{i=\ell}^{n-1}\Delta_i(t)
       +F_n(\bt,\uvec).
 \label{eq:recur}
\end{equation}

It remains to bound $F_n(\bt,\uvec)$. We condition on $\ww$
and $\tau$ to keep $\uvec(\tau)$ fixed when applying the
Cauchy--Schwarz inequality. By Eq.~(\ref{eq:F}) and the
reversibility of $K^n$, we have
\begin{equation}
\begin{aligned}
F_n(\bm b_t,\bm u)&=\mathbb E_{\bm w}
\sum_{\sigma,\tau}
p_t(\sigma)(K^n)_{\sigma\tau}
\bigl(\bm b_t(\sigma)\cdot\bm u(\tau)\bigr)_-\\
&=\mathbb E_{\bm w}
\sum_\tau p_t(\tau)
\left[
\sum_\sigma(K^n)_{\tau\sigma}
\bigl(\bm b_t(\sigma)\cdot\bm u(\tau)\bigr)_-
\right].
\end{aligned}
\label{eq:conditionalF}
\end{equation}
The term in brackets is a conditional expectation given $\ww$
and $\tau$. Applying Jensen's inequality to the joint law of
$\ww$ and $\tau$, with $\tau$ distributed according to $p_t$
for fixed $\ww$, gives
\begin{equation}
\begin{aligned}
&F_n(\bm b_t,\bm u)^2\le\mathbb E_{\bm w}
\sum_\tau p_t(\tau)
\left[
\sum_\sigma(K^n)_{\tau\sigma}
\bigl(\bm b_t(\sigma)\cdot\bm u(\tau)\bigr)_-
\right]^2.
\end{aligned}
\label{eq:squaredF}
\end{equation}

For fixed $\ww$ and $\tau$, let $a_\sigma$ be the indicator of
the event $\bt(\sigma)\cdot\uvec(\tau)<0$.
By the Cauchy--Schwarz inequality and the bound
$\norm{\uvec(\tau)}\le1$, we have
\begin{align}
 & \left[\sum_\sigma(K^n)_{\tau\sigma}
    \negp{\bt(\sigma)\cdot\uvec(\tau)}\right]^2
 =\left[\uvec(\tau)\cdot\sum_\sigma(K^n)_{\tau\sigma}
              a_\sigma\bt(\sigma)\right]^2\notag\\
 &\qquad\le \left\|\sum_\sigma(K^n)_{\tau\sigma}a_\sigma\bt(\sigma)\right\|^2\notag\\
 &\qquad\le\sum_{\sigma,\rho}(K^n)_{\tau\sigma}(K^n)_{\tau\rho}
        \bigl(\bt(\sigma)\cdot\bt(\rho)\bigr)_+ .
\label{eq:positive}
\end{align}
In the first line, the minus sign disappears upon squaring.
For the last inequality, we expand the squared norm and use
$0\le a_\sigma a_\rho\le1$ to obtain
\[
 a_\sigma a_\rho\,\bt(\sigma)\cdot\bt(\rho)
 \le\bigl(\bt(\sigma)\cdot\bt(\rho)\bigr)_+.
\]
Thus only the transition probabilities in the last line of
Eq.~(\ref{eq:positive}) depend on $\tau$. Substituting this
bound into Eq.~(\ref{eq:squaredF}), using detailed balance for
$K^n$, and summing over $\tau$, we obtain
\begin{equation}
\begin{aligned}
&F_n(\bm b_t,\bm u)^2\\
&\quad\le\mathbb E_{\bm w}
\sum_{\sigma,\rho}\sum_\tau p_t(\tau)
(K^n)_{\tau\sigma}(K^n)_{\tau\rho}
\bigl(\bt(\sigma)\cdot\bt(\rho)\bigr)_+
\\
&\quad=\mathbb E_{\bm w}
\sum_{\sigma,\rho}\sum_\tau p_t(\sigma)
(K^n)_{\sigma\tau}(K^n)_{\tau\rho}
\bigl(\bt(\sigma)\cdot\bt(\rho)\bigr)_+\\
&\quad=\mathbb E_{\bm w}
\sum_{\sigma,\rho} p_t(\sigma)
(K^{2n})_{\sigma\rho}
\bigl(\bt(\sigma)\cdot\bt(\rho)\bigr)_+.
\end{aligned}
\label{eq:Ktwice}
\end{equation}

Writing $x_+=x+x_-$ and using Eqs.~(\ref{eq:inner})
and~(\ref{eq:Delta}), we obtain
\begin{align}
 \FF n{\bt}{\uvec}^{\,2}
 &\le \Ew\sum_{\sigma,\rho}p_t(\sigma)(K^{2n})_{\sigma\rho}
             \bigl(\bt(\sigma)\cdot\bt(\rho)\bigr)_+\notag\\
 &=\Ew\inn{\bt}{K^{2n}\bt}+\Delta_{2n}(t)\notag\\
 &=\Ew\inn{\uvec}{K^{2n}(I-K)^2\uvec}+\Delta_{2n}(t)\notag\\
 &\le \frac1{(n+1)^2} + \Delta_{2n}(t).
 \label{eq:key}
\end{align}
The second equality follows from $\bt=(I-K)\uvec$ and the
self-adjointness of $K$. For the last inequality, note that
$\inn{\uvec}{\uvec}\le1$ and that every eigenvalue $\lambda$ of
$K$ lies in $[0,1]$. By Eq.~(\ref{eq:eigen}) with $q=n$,
$\lambda^{2n}(1-\lambda)^2\le(n+1)^{-2}$.
Taking the square root of the bound in Eq.~(\ref{eq:key}) and
substituting it into Eq.~(\ref{eq:recur}) completes the proof
of Lemma~\ref{lem:error}.\fin

\section{Proof of Lemma~\ref{lem:uniform}}

Let $V\ge e^e$ and $\varepsilon=(\log\log V)/\log V$.
We seek a single $t\in(0,V-\sqrt V]$ such that
$\Delta_\ell(t)\le4\sqrt{\varepsilon}$ for every positive
integer $\ell$.
In Eq.~(\ref{eq:Delta}), both the weights
$p_t(\sigma)(K^\ell)_{\sigma\tau}$ and the vectors in the inner
product depend on the Gaussian field $\ww$. We write $\ww=\xx+\yy$
and replace $\bt$ in the inner product by $\ba$, which depends
only on $\xx$. We can then average over $\yy$ with the vectors
held fixed.

Fix $0\le a<t\le V$ and set $r=t-a$ and $s=V-t$. Write
$\hh=\xx+\yy+\zz$, where $\xx$, $\yy$, and $\zz$ are independent
centered Gaussian fields with covariance matrices $aI_D$, $rI_D$,
and $sI_D$, respectively. We denote expectation over all the
Gaussian fields by $\E$.

For $0\le v\le V$, let $\ww\sim\G(\bm0,vI_D)$ and
$\bm\zeta_v\sim\G(\bm0,(V-v)I_D)$ be independent. Define $p_v$
and $K_v$ by Eq.~(\ref{eq:kernel}) with $\hh=\ww+\bm\zeta_v$
and with the expectation taken over $\bm\zeta_v$ at fixed $\ww$.
In particular,
\[
 p_v(\sigma;\ww)=\E_{\bm\zeta_v}G_{\ww+\bm\zeta_v}(\sigma).
\]
We suppress the dependence on $\ww$ and set $\bv=\uvec-K_v\uvec$.
At $v=a$ and $v=t$, we take $\ww=\xx$ and $\ww=\xx+\yy$,
respectively. A Gaussian field of zero variance is identically
zero, so $p_0$ is deterministic and $p_V=G_{\hh}$.
We use the same convention at the endpoints in Eq.~(\ref{eq:Delta}).
We write $K=K_t$ and define
\begin{equation}
 M(v)=\E\sum_\sigma p_v(\sigma)\norm{\bv(\sigma)}^2.
\label{eq:M}
\end{equation}

The increment $M(t)-M(a)$ controls the error incurred when
we replace $\bt$ by $\ba$ in Eq.~(\ref{eq:Delta}).

\begin{lemma}\label{lem:change}
We have $0\le M(a)\le M(t)\le1$. Moreover, for every positive
integer $\ell$,
\begin{equation}
\begin{aligned}
&\Delta_\ell(t)
\leq 2\sqrt{M(t)-M(a)}\\
&\quad+\mathbb E\sum_{\sigma,\tau}
p_t(\sigma)(K^\ell)_{\sigma\tau}
\bigl(\bm b_a(\sigma)\cdot\bm b_a(\tau)\bigr)_- .
\end{aligned}
\label{eq:LCchange}
\end{equation}
\end{lemma}

The weights in Eq.~(\ref{eq:LCchange}) are the same as in
Eq.~(\ref{eq:Delta}). The next lemma estimates the contribution
of the inner product involving $\ba$.

\begin{lemma}\label{lem:rest}
For every positive integer $\ell$,
\begin{equation}
\begin{aligned}
&\mathbb E\sum_{\sigma,\tau}
p_t(\sigma)(K^\ell)_{\sigma\tau}
\bigl(\bm b_a(\sigma)\cdot\bm b_a(\tau)\bigr)_-\\
&\qquad\leq M(t)-M(a)+\frac{s/2+2\log2}{r}.
\end{aligned}
\label{eq:LCrest}
\end{equation}
\end{lemma}

We prove Lemma~\ref{lem:change} in Sect.~\ref{sec:LCthree}
and Lemma~\ref{lem:rest} in
Sects.~\ref{sec:LCfour}--\ref{sec:entropy}.

Combining Eqs.~(\ref{eq:LCchange}) and~(\ref{eq:LCrest}), we obtain
\begin{equation}
\Delta_\ell(t)
\leq2\sqrt{M(t)-M(a)}
+M(t)-M(a)
+\frac{s/2+2\log2}{r}
.
\label{eq:LCbound}
\end{equation}
The right-hand side is independent of $\ell$.

For $4\sqrt{\varepsilon}\ge1$, a simpler estimate suffices.
Since $p_t$ is stationary for $K$,
both marginals of $p_t(\sigma)(K^\ell)_{\sigma\tau}$ are $p_t$.
Applying $2(\bm b\cdot\bm c)_-\le\norm{\bm b}^2+\norm{\bm c}^2$
in Eq.~(\ref{eq:Delta}) and using Eq.~(\ref{eq:M}) and
Lemma~\ref{lem:change}, we obtain
\begin{equation}
 \Del\le\frac12\E\sum_{\sigma,\tau}p_t(\sigma)(K^\ell)_{\sigma\tau}
 \bigl(\norm{\bt(\sigma)}^2+\norm{\bt(\tau)}^2\bigr)=M(t)\le1.
\label{eq:unitBound}
\end{equation}
Thus, if $4\sqrt{\varepsilon}\ge1$, we may take $t=V-\sqrt V$
in Eq.~(\ref{eq:C}).

Suppose now that $\varepsilon<1/16$. In view of
Eq.~(\ref{eq:LCbound}), we seek an interval $[a,t]$ for which
$M(t)-M(a)$ is small and $r=t-a$ is large compared with both
$s=V-t$ and $1$. To keep $r/s$ constant across the intervals
$[t_{j-1},t_j]$, we choose the remaining variances $V-t_j$
to form a geometric progression. Specifically, we set
\begin{equation}
 t_j=V-V^{1-j\varepsilon/2}\qquad(0\le j\le\lfloor1/\varepsilon\rfloor).
 \label{eq:scaleGrid}
\end{equation}
Choose $j$ minimizing $M(t_j)-M(t_{j-1})$ over
$1\le j\le\lfloor1/\varepsilon\rfloor$ and set
$[a,t]=[t_{j-1},t_j]$. By Lemma~\ref{lem:change}, the
increments are nonnegative and sum to at most one. Hence
\begin{equation}
 M(t)-M(a)\le\frac{1}{\lfloor1/\varepsilon\rfloor}\le\frac{4\varepsilon}{3}.
 \label{eq:Minc}
\end{equation}
Since $j\varepsilon\le1$, we have $s=V-t_j\ge\sqrt V$, so
$t\le V-\sqrt V$ as required. Moreover,
$r/s=(V-t_{j-1})/(V-t_j)-1=V^{\varepsilon/2}-1=\sqrt{\log V}-1$.
Since $\log V\ge1/\varepsilon>16$, we have $s\ge\sqrt V>8\log2$.
It follows that
\begin{equation}
 \frac{s/2+2\log 2}{r}
 \le\frac{3/4}{\sqrt{\log V}-1}
 \le\frac{1}{\sqrt{\log V}}\le\sqrt{\varepsilon}.
\label{eq:scaleError}
\end{equation}
Substituting Eqs.~(\ref{eq:Minc}) and~(\ref{eq:scaleError})
into Eq.~(\ref{eq:LCbound}) gives
$\Del\le 2\sqrt{4\varepsilon/3}+4\varepsilon/3+\sqrt{\varepsilon}
\le4\sqrt{\varepsilon}$, where the last inequality uses
$\sqrt{\varepsilon}<1/4$. Since the choice of $t$ is independent
of $\ell$, this proves Lemma~\ref{lem:uniform}.\fin

\subsection{Increments of \texorpdfstring{$M$}{M}}\label{sec:LCthree}

To prove Lemma~\ref{lem:change}, we first express $M(t)-M(a)$
as the mean squared difference between $\bt$ and $\ba$.
Differentiating Eq.~(\ref{eq:GaussianGibbs}) with respect to $\hh$
gives
$\nabla_{\hh}G_{\hh}(\sigma)=G_{\hh}(\sigma)(\uvec(\sigma)-\av{\uvec})$.
Taking $\hh=\ww+\bm\zeta_v$, averaging over $\bm\zeta_v$, and
using the definitions of $p_v$, $K_v$, and $\bv$, we obtain
\begin{equation}
 \nabla_{\ww}p_v(\sigma)=p_v(\sigma)\bv(\sigma).
 \label{eq:gradP}
\end{equation}
Since $\yy+\zz$ has covariance matrix $(V-a)I_D$, averaging
$p_t$ over $\yy$ gives $p_a$. Differentiating this relation
with respect to $\xx$ and using Eq.~(\ref{eq:gradP}) gives
the corresponding relation for the gradients. Thus,
\begin{equation}
 \E_{\yy}p_t(\sigma)=p_a(\sigma),\qquad
 \E_{\yy}\bigl[p_t(\sigma)\bt(\sigma)\bigr]=p_a(\sigma)\bs.
\label{eq:conditional}
\end{equation}
When $a=0$, we set $\xx=\bm0$ after differentiation.

We expand the squared difference and average first over $\yy$.
Since $\ba$ depends only on $\xx$, Eqs.~(\ref{eq:conditional})
and~(\ref{eq:M}) give
\begin{equation}
\begin{aligned}
&\mathbb E\sum_\sigma p_t(\sigma)
\|\bm b_t(\sigma)-\bm b_a(\sigma)\|^2\\
&=\mathbb E\sum_\sigma p_t(\sigma)
\|\bm b_t(\sigma)\|^2\\
&\quad-2\mathbb E_{\bm x}\sum_\sigma
\bm b_a(\sigma)\cdot
\mathbb E_{\bm y}[p_t(\sigma)\bm b_t(\sigma)]\\
&\quad+\mathbb E_{\bm x}\sum_\sigma
\|\bm b_a(\sigma)\|^2
\mathbb E_{\bm y}[p_t(\sigma)]\\
&=M(t)-2\mathbb E_{\bm x}\sum_\sigma
p_a(\sigma)\|\bm b_a(\sigma)\|^2\\
&\quad+\mathbb E_{\bm x}\sum_\sigma
p_a(\sigma)\|\bm b_a(\sigma)\|^2\\
&=M(t)-2M(a)+M(a)\\
&=M(t)-M(a).
\end{aligned}
\label{eq:diff}
\end{equation}
In particular, $M$ is nondecreasing. At $v=V$,
Eqs.~(\ref{eq:kernel}) and~(\ref{eq:b}) give $p_V=G_{\hh}$
and $\bm b_V=\bm u-\av{\bm u}$. Since $\norm{\bm u}\le1$,
we conclude that
\begin{equation}
 0\le M(v)\le M(V)=\E\bigl[\av{\norm{\bm u}^2}-\norm{\av{\bm u}}^2\bigr]\le1.
 \label{eq:Mbound}
\end{equation}

We now estimate the effect of replacing $\bt$ by $\ba$ in
$\Delta_\ell(t)$. By stationarity,
\begin{equation}
\sum_\tau p_t(\sigma)(K^\ell)_{\sigma\tau}=p_t(\sigma),\qquad
\sum_\sigma p_t(\sigma)(K^\ell)_{\sigma\tau}=p_t(\tau).
\label{eq:marginals}
\end{equation}
We write the inner product in Eq.~(\ref{eq:Delta}) as
\begin{equation}
\begin{aligned}
\bm b_t(\sigma)\cdot\bm b_t(\tau)
&=(\bm b_t-\bm b_a)(\sigma)\cdot\bm b_t(\tau)\\
&\quad+\bm b_a(\sigma)\cdot(\bm b_t-\bm b_a)(\tau)\\
&\quad+\bm b_a(\sigma)\cdot\bm b_a(\tau).
\end{aligned}
\label{eq:splitInner}
\end{equation}
Applying $(x+y)_-\le |x|+y_-$ twice in Eq.~(\ref{eq:Delta})
gives
\begin{equation}
\begin{aligned}
\Delta_\ell(t)
&=\mathbb E\sum_{\sigma,\tau}p_t(\sigma)(K^\ell)_{\sigma\tau}
\bigl(\bm b_t(\sigma)\cdot\bm b_t(\tau)\bigr)_-\\
&\leq\mathbb E\sum_{\sigma,\tau}p_t(\sigma)(K^\ell)_{\sigma\tau}
\big|(\bm b_t-\bm b_a)(\sigma)\cdot\bm b_t(\tau)\big|\\
&\quad+\mathbb E\sum_{\sigma,\tau}p_t(\sigma)(K^\ell)_{\sigma\tau}
\big|\bm b_a(\sigma)\cdot(\bm b_t-\bm b_a)(\tau)\big|\\
&\quad+\mathbb E\sum_{\sigma,\tau}p_t(\sigma)(K^\ell)_{\sigma\tau}
\bigl(\bm b_a(\sigma)\cdot\bm b_a(\tau)\bigr)_-.
\end{aligned}
\label{eq:threeTerms}
\end{equation}

We apply the Cauchy--Schwarz inequality to the two terms
involving $\bt-\ba$. For the first term, we sum over $\tau$
in the first factor and over $\sigma$ in the second using
Eq.~(\ref{eq:marginals}). Equations~(\ref{eq:M}),
(\ref{eq:diff}), and~(\ref{eq:Mbound}) then give
\begin{align}
&\mathbb E\sum_{\sigma,\tau}p_t(\sigma)(K^\ell)_{\sigma\tau}
\big|(\bm b_t-\bm b_a)(\sigma)\cdot\bm b_t(\tau)\big|\notag\\
&\leq
\left(
\mathbb E\sum_{\sigma,\tau}p_t(\sigma)(K^\ell)_{\sigma\tau}
\|(\bm b_t-\bm b_a)(\sigma)\|^2
\right)^{1/2}\notag\\
&\qquad\quad\left(
\mathbb E\sum_{\sigma,\tau}p_t(\sigma)(K^\ell)_{\sigma\tau}
\|\bm b_t(\tau)\|^2
\right)^{1/2}\notag\\
&=
\left(
\mathbb E\sum_\sigma p_t(\sigma)
\|(\bm b_t-\bm b_a)(\sigma)\|^2
\right)^{1/2}
\left(
\mathbb E\sum_\tau p_t(\tau)
\|\bm b_t(\tau)\|^2
\right)^{1/2}\notag\\
&=\sqrt{M(t)-M(a)}\sqrt{M(t)}\notag\\
&\leq\sqrt{M(t)-M(a)}.
\label{eq:leftError}
\end{align}
For the second term, we apply Eq.~(\ref{eq:diff}) to the
factor involving $\tau$ and obtain
\begin{align}
&\mathbb E\sum_{\sigma,\tau}p_t(\sigma)(K^\ell)_{\sigma\tau}
\big|\bm b_a(\sigma)\cdot(\bm b_t-\bm b_a)(\tau)\big|\notag\\
&\leq
\left(
\mathbb E\sum_\sigma p_t(\sigma)
\|\bm b_a(\sigma)\|^2
\right)^{1/2}\left(
\mathbb E\sum_\tau p_t(\tau)
\|(\bm b_t-\bm b_a)(\tau)\|^2
\right)^{1/2}\notag\\
&=\sqrt{M(a)}\sqrt{M(t)-M(a)}\notag\\
&\leq\sqrt{M(t)-M(a)}.
\label{eq:rightError}
\end{align}
Here the first factor is $\sqrt{M(a)}$ because $\ba$ is
independent of $\yy$. Indeed, by Eq.~(\ref{eq:conditional}),
\begin{equation}
\begin{aligned}
\mathbb E\sum_\sigma p_t(\sigma)\|\bm b_a(\sigma)\|^2
&=\mathbb E_{\bm x}\sum_\sigma
\mathbb E_{\bm y}[p_t(\sigma)]
\|\bm b_a(\sigma)\|^2\\
&=\mathbb E_{\bm x}\sum_\sigma
p_a(\sigma)\|\bm b_a(\sigma)\|^2\\
&=M(a).
\end{aligned}
\label{eq:normA}
\end{equation}
Substituting Eqs.~(\ref{eq:leftError}) and~(\ref{eq:rightError})
into Eq.~(\ref{eq:threeTerms}) proves Lemma~\ref{lem:change}.\fin

\subsection{Gaussian integration by parts}\label{sec:LCfour}

We now prove Lemma~\ref{lem:rest}. Gaussian integration by parts
will give the term $-M(a)$ in Eq.~(\ref{eq:LCrest}), and a
relative entropy estimate will give the term $M(t)$.

For any $r>0$, the negative part of $x$ can be written as
\begin{equation}
x_-=\frac1r\log\max\{1,e^{-rx}\}.
\label{eq:negativeLog}
\end{equation}
Taking $x=\bs\cdot\br$ and using Eq.~(\ref{eq:LCchange}),
we obtain
\begin{equation}
\begin{aligned}
\Delta_\ell(t)
&\leq 2\sqrt{M(t)-M(a)}\\
&\quad+\frac1r\mathbb E\sum_{\sigma,\tau}
p_t(\sigma)(K^\ell)_{\sigma\tau}\log\max\left\{
1,e^{-r\bm b_a(\sigma)\cdot\bm b_a(\tau)}
\right\}.
\end{aligned}
\label{eq:LClogmax}
\end{equation}
For any vector $\bm b$ independent of $\yy$, set
\begin{equation}
 L(\bm b)=\exp\!\left(\yy\cdot\bm b-\frac r2\norm{\bm b}^2\right).
 \label{eq:L}
\end{equation}
Since $\yy\sim\G(\bm0,rI_D)$, we have $\E_{\yy}L(\bm b)=1$.
Expanding $\norm{\bs+\br}^2$ in Eq.~(\ref{eq:L}) gives
\begin{equation}
 e^{-r\bs\cdot\br}
 =\frac{L(\bs+\br)}{L(\bs)L(\br)}.
 \label{eq:Lratio}
\end{equation}
We substitute this expression into Eq.~(\ref{eq:LClogmax})
and factor the denominator out of the maximum. The two terms
$\log L(\bs)$ and $\log L(\br)$ have the same expectation
by Eq.~(\ref{eq:marginals}). Thus,
\begin{equation}
\begin{aligned}
&\Delta_\ell(t)
\leq2\sqrt{M(t)-M(a)}\\
&\quad+\frac1r\mathbb E\sum_{\sigma,\tau}
p_t(\sigma)(K^\ell)_{\sigma\tau}\log\max\Bigl\{
L(\bm b_a(\sigma))L(\bm b_a(\tau)),\\
&\hspace{14em}L(\bm b_a(\sigma)+\bm b_a(\tau))
\Bigr\}\\
&\quad-\frac2r\mathbb E\sum_\sigma
p_t(\sigma)\log L(\bm b_a(\sigma)).
\end{aligned}
\label{eq:LCtwoL}
\end{equation}

To evaluate the last term, we integrate by parts with respect
to $\yy$. Since $p_t$ depends on $\xx$ and $\yy$ only through
$\xx+\yy$, we have $\nabla_{\yy}p_t=\nabla_{\xx}p_t$.
Using Eqs.~(\ref{eq:conditional}) and~(\ref{eq:gradP}), we obtain
\begin{equation}
\begin{aligned}
\mathbb E_{\bm y}[\bm y p_t(\sigma)]
&=r\mathbb E_{\bm y}\nabla_{\bm y}p_t(\sigma)\\
&=r\nabla_{\bm x}p_a(\sigma)\\
&=rp_a(\sigma)\bm b_a(\sigma).
\end{aligned}
\label{eq:ibp}
\end{equation}
In $\log L(\bs)$, we use Eq.~(\ref{eq:ibp}) for the term
linear in $\yy$ and Eq.~(\ref{eq:normA}) for the squared norm.
This gives
\begin{equation}
\begin{aligned}
&\mathbb E\sum_\sigma
p_t(\sigma)\log L(\bm b_a(\sigma))\\
&=\mathbb E\sum_\sigma p_t(\sigma)
\left(
\bm y\cdot\bm b_a(\sigma)
-\frac r2\|\bm b_a(\sigma)\|^2
\right)\\
&=\mathbb E_{\bm x}\sum_\sigma
\bm b_a(\sigma)\cdot
\mathbb E_{\bm y}[\bm y p_t(\sigma)]
-\frac r2M(a)\\
&=rM(a)-\frac r2M(a)\\
&=\frac r2M(a).
\end{aligned}
\label{eq:logL}
\end{equation}
The last term in Eq.~(\ref{eq:LCtwoL}) therefore equals $-M(a)$,
and we obtain
\begin{equation}
\begin{aligned}
&\Delta_\ell(t)
\leq2\sqrt{M(t)-M(a)}-M(a)\\
&\quad+\frac1r\mathbb E\sum_{\sigma,\tau}
p_t(\sigma)(K^\ell)_{\sigma\tau}\log\max\Bigl\{
L(\bm b_a(\sigma))L(\bm b_a(\tau)),\\
&\hspace{14em}L(\bm b_a(\sigma)+\bm b_a(\tau))
\Bigr\}.
\end{aligned}
\label{eq:LCsingle}
\end{equation}

\subsection{Change of measure}

It remains to bound the expected logarithm in
Eq.~(\ref{eq:LCsingle}) by $rM(t)+s/2+2\log2$.
Applying Jensen's inequality directly to the average over
$\sigma$ and $\tau$ gives the upper bound
\begin{equation}
\begin{aligned}
&\mathbb E\log\sum_{\sigma,\tau}
p_t(\sigma)(K^\ell)_{\sigma\tau}\max\Bigl\{
L(\bm b_a(\sigma))L(\bm b_a(\tau)),\\
&\hspace{11em}L(\bm b_a(\sigma)+\bm b_a(\tau))
\Bigr\}.
\end{aligned}
\label{eq:directJensen}
\end{equation}
The weights $p_t(\sigma)(K^\ell)_{\sigma\tau}$ depend on $\yy$,
so we cannot use $\E_{\yy}L(\bm b)=1$ directly in
Eq.~(\ref{eq:directJensen}). To separate the weights from the
field $\yy$, we change the reference measure to the product
measure $p_a(\sigma)p_a(\tau)$, which depends only on $\xx$.

All entries of $K$ and hence of $K^\ell$ are strictly positive.
Before applying Jensen's inequality, we write
\begin{equation}
\begin{aligned}
&\log\max\Bigl\{
L(\bm b_a(\sigma))L(\bm b_a(\tau)),
L(\bm b_a(\sigma)+\bm b_a(\tau))
\Bigr\}\\
&=\log\biggl[
\frac{p_a(\sigma)p_a(\tau)}
{p_t(\sigma)(K^\ell)_{\sigma\tau}}
\max\Bigl\{
L(\bm b_a(\sigma))L(\bm b_a(\tau)),\\
&\hspace{10em}L(\bm b_a(\sigma)+\bm b_a(\tau))
\Bigr\}
\biggr]\\
&\quad+\log\frac{p_t(\sigma)(K^\ell)_{\sigma\tau}}
{p_a(\sigma)p_a(\tau)}.
\end{aligned}
\label{eq:logSplit}
\end{equation}
For the numerator in the first logarithm on the right, we
introduce the notation
\begin{equation}
\begin{aligned}
W_{\sigma\tau}
&=p_a(\sigma)p_a(\tau)\\
&\quad\times\max\Bigl\{
L(\bm b_a(\sigma))L(\bm b_a(\tau)),
L(\bm b_a(\sigma)+\bm b_a(\tau))
\Bigr\}.
\end{aligned}
\label{eq:W}
\end{equation}
Substituting Eq.~(\ref{eq:logSplit}) into Eq.~(\ref{eq:LCsingle})
gives
\begin{equation}
\begin{aligned}
\Delta_\ell(t)
&\leq2\sqrt{M(t)-M(a)}-M(a)\\
&\quad+\frac1r\mathbb E\sum_{\sigma,\tau}
p_t(\sigma)(K^\ell)_{\sigma\tau}
\log\frac{W_{\sigma\tau}}
{p_t(\sigma)(K^\ell)_{\sigma\tau}}\\
&\quad+\frac1r\mathbb E\sum_{\sigma,\tau}
p_t(\sigma)(K^\ell)_{\sigma\tau}
\log\frac{p_t(\sigma)(K^\ell)_{\sigma\tau}}
{p_a(\sigma)p_a(\tau)}.
\end{aligned}
\label{eq:LCtwolog}
\end{equation}
Let $A_\ell$ and $B_\ell$ denote the first and second expected
logarithms in Eq.~(\ref{eq:LCtwolog}), respectively, without
the factors $1/r$. The second, $B_\ell$, is an expected relative
entropy. To see precisely what is needed for Lemma~\ref{lem:rest},
observe that Eqs.~(\ref{eq:Lratio}), (\ref{eq:logL}),
(\ref{eq:logSplit}), and~(\ref{eq:W}) give the identity
\[
 \E\sum_{\sigma,\tau}p_t(\sigma)(K^\ell)_{\sigma\tau}
 \bigl(\bs\cdot\br\bigr)_-
 =-M(a)+\frac{A_\ell+B_\ell}{r}.
\]

We first estimate the term involving $W_{\sigma\tau}$. Since
$p_t(\sigma)(K^\ell)_{\sigma\tau}$ is a probability distribution
on pairs of configurations, Jensen's inequality gives
\begin{equation}
\begin{aligned}
&\mathbb E\sum_{\sigma,\tau}
p_t(\sigma)(K^\ell)_{\sigma\tau}
\log\frac{W_{\sigma\tau}}
{p_t(\sigma)(K^\ell)_{\sigma\tau}}\\
&\quad\leq\mathbb E\log\sum_{\sigma,\tau}
p_t(\sigma)(K^\ell)_{\sigma\tau}
\frac{W_{\sigma\tau}}
{p_t(\sigma)(K^\ell)_{\sigma\tau}}\\
&\quad=\mathbb E\log\sum_{\sigma,\tau}W_{\sigma\tau}.
\end{aligned}
\label{eq:logJensen}
\end{equation}
Bounding the maximum in Eq.~(\ref{eq:W}) by the sum of its
arguments and factoring the first double sum, we obtain
\begin{equation}
\begin{aligned}
\sum_{\sigma,\tau}W_{\sigma\tau}
&\leq
\left(\sum_\sigma p_a(\sigma)L(\bm b_a(\sigma))\right)^2\\
&\quad+\sum_{\sigma,\tau}p_a(\sigma)p_a(\tau)
L(\bm b_a(\sigma)+\bm b_a(\tau)).
\end{aligned}
\label{eq:Wsum}
\end{equation}
Expanding the square in Eq.~(\ref{eq:Wsum}) would give products
of exponentials of the same Gaussian field $\yy$. The expectation
of such a product need not be one. We therefore take the square
root before averaging.
Using $\sqrt{x+y}\le\sqrt{x}+\sqrt{y}$ for $x,y\ge0$, we obtain
\begin{equation}
\begin{aligned}
\sqrt{\sum_{\sigma,\tau}W_{\sigma\tau}}
&\leq\sum_\sigma p_a(\sigma)L(\bm b_a(\sigma))\\
&\quad+\sqrt{\sum_{\sigma,\tau}p_a(\sigma)p_a(\tau)
L(\bm b_a(\sigma)+\bm b_a(\tau))}.
\end{aligned}
\label{eq:Wroot}
\end{equation}
For fixed $\xx$, both $p_a$ and $\ba$ are independent of $\yy$.
We average over $\yy$, applying Jensen's inequality to the square
root in the second term. Since $\E_{\yy}L(\bm b)=1$ for each
vector $\bm b$ in Eq.~(\ref{eq:Wroot}) and
$\sum_\sigma p_a(\sigma)=1$, we obtain
\begin{align}
\mathbb E_{\bm y}\sqrt{\sum_{\sigma,\tau}W_{\sigma\tau}}
&\leq\sum_\sigma p_a(\sigma)
\mathbb E_{\bm y}L(\bm b_a(\sigma))\notag\\
&\quad+\sqrt{\sum_{\sigma,\tau}p_a(\sigma)p_a(\tau)
\mathbb E_{\bm y}L(\bm b_a(\sigma)+\bm b_a(\tau))}\notag\\
&=1+1=2.
\label{eq:Wavg}
\end{align}
A further application of Jensen's inequality, now to the
logarithm, gives
\begin{equation}
\begin{aligned}
\mathbb E\log\sum_{\sigma,\tau}W_{\sigma\tau}
&=2\mathbb E_{\bm x}\mathbb E_{\bm y}
\log\sqrt{\sum_{\sigma,\tau}W_{\sigma\tau}}\\
&\leq2\mathbb E_{\bm x}\log
\mathbb E_{\bm y}\sqrt{\sum_{\sigma,\tau}W_{\sigma\tau}}\\
&\leq2\log2.
\end{aligned}
\label{eq:logW}
\end{equation}
Combining Eqs.~(\ref{eq:logJensen}) and~(\ref{eq:logW}) with
Eq.~(\ref{eq:LCtwolog}), we obtain
\begin{equation}
\begin{aligned}
\Delta_\ell(t)
&\leq2\sqrt{M(t)-M(a)}-M(a)
+\frac{2\log2}{r}\\
&\quad+\frac1r\mathbb E\sum_{\sigma,\tau}
p_t(\sigma)(K^\ell)_{\sigma\tau}
\log\frac{p_t(\sigma)(K^\ell)_{\sigma\tau}}
{p_a(\sigma)p_a(\tau)}.
\end{aligned}
\label{eq:LCfirst}
\end{equation}

\subsection{Relative entropy bound}\label{sec:entropy}

We next estimate $B_\ell$, the expected relative entropy of
$p_t(\sigma)(K^\ell)_{\sigma\tau}$ with respect to
$p_a(\sigma)p_a(\tau)$. Expanding the logarithm gives
\begin{equation}
\begin{aligned}
&\mathbb E\sum_{\sigma,\tau}
p_t(\sigma)(K^\ell)_{\sigma\tau}
\log\frac{p_t(\sigma)(K^\ell)_{\sigma\tau}}
{p_a(\sigma)p_a(\tau)}\\
&=\mathbb E\sum_\sigma p_t(\sigma)\log p_t(\sigma)\\
&\quad-2\mathbb E\sum_\sigma p_a(\sigma)\log p_a(\sigma)\\
&\quad+\mathbb E\sum_{\sigma,\tau}
p_t(\sigma)(K^\ell)_{\sigma\tau}
\log(K^\ell)_{\sigma\tau}.
\end{aligned}
\label{eq:relativeEntropy}
\end{equation}
Here we used Eq.~(\ref{eq:marginals}) to sum over either
configuration. In the terms involving $\log p_a$, we then
averaged over $\yy$ using $\E_{\yy}p_t(\sigma)=p_a(\sigma)$
from Eq.~(\ref{eq:conditional}). For $0\le v\le V$, set
\begin{equation}
H(v)=\mathbb E\sum_\sigma p_v(\sigma)\log p_v(\sigma).
\label{eq:entropy}
\end{equation}
To estimate the last term in Eq.~(\ref{eq:relativeEntropy}),
we use the convexity of $x\mapsto x\log x$ twice.
First, each row of $K^\ell=K^{\ell-1}K$ is a convex combination
of the rows of $K$. We apply Jensen's inequality with the
corresponding row of $K^{\ell-1}$ as weights and use
$p_tK^{\ell-1}=p_t$.

Second, for fixed $\sigma$, Eq.~(\ref{eq:kernel}) expresses
$K_{\sigma\tau}$ as the average of $G_{\hh}(\tau)$ with respect
to the Gaussian law of $\zz$ weighted by
$G_{\hh}(\sigma)/p_t(\sigma)$. Since this weight has expectation
one, Jensen's inequality applies again. We thus obtain
\begin{equation}
\begin{aligned}
&\mathbb E\sum_{\sigma,\tau}
p_t(\sigma)(K^\ell)_{\sigma\tau}
\log(K^\ell)_{\sigma\tau}\\
&\quad\leq\mathbb E\sum_{\sigma,\tau}
p_t(\sigma)K_{\sigma\tau}\log K_{\sigma\tau}\\
&\quad\leq\mathbb E\sum_{\sigma,\tau}
G_{\bm h}(\sigma)G_{\bm h}(\tau)
\log G_{\bm h}(\tau)\\
&\quad=H(V).
\end{aligned}
\label{eq:kernelEntropy}
\end{equation}
The last equality follows from $p_V=G_{\hh}$ and
$\sum_\sigma G_{\hh}(\sigma)=1$. Thus the expected relative
entropy in Eq.~(\ref{eq:relativeEntropy}) is at most
$H(t)+H(V)-2H(a)$. Substituting this bound into
Eq.~(\ref{eq:LCfirst}) gives
\begin{equation}
\begin{aligned}
\Delta_\ell(t)
&\leq2\sqrt{M(t)-M(a)}-M(a)\\
&\quad+\frac{2\log2}{r}+\frac{H(t)+H(V)-2H(a)}r.
\end{aligned}
\label{eq:LCsecond}
\end{equation}

To estimate the increments of $H$, we differentiate
Eq.~(\ref{eq:entropy}) for $0<v<V$. The components of $\ww$
have variance $v$, whereas those of $\bm\zeta_v$ have variance
$V-v$. By Gaussian integration by parts, differentiating the
outer expectation over $\ww$ contributes the operator
$\tfrac12\nabla_{\ww}^2$. Differentiating the inner expectation
over $\bm\zeta_v$ at fixed $\ww$ gives
$\partial_v p_v=-\tfrac12\nabla_{\ww}^2p_v$.
The chain rule and Eqs.~(\ref{eq:gradP}) and~(\ref{eq:M}) yield
\begin{equation}
\begin{aligned}
2H'(v)
&=\E\sum_\sigma(2\partial_v+\nabla_{\ww}^2)
  \bigl(p_v(\sigma)\log p_v(\sigma)\bigr)\\
&=\E\sum_\sigma\frac{\norm{\nabla_{\ww}p_v(\sigma)}^2}{p_v(\sigma)}=M(v).
\end{aligned}
\label{eq:entropyDerivative}
\end{equation}
Since the configuration space is finite and $\uvec$ is bounded,
the first and second derivatives of $G_{\hh}(\sigma)$ with respect
to $\hh$ are bounded in absolute value by a constant times
$G_{\hh}(\sigma)$. Moreover, $\log p_v(\sigma)$ grows at most
linearly in $\norm{\ww}$. These bounds justify differentiation
under the expectation and the continuous extension of
Eq.~(\ref{eq:entropyDerivative}) to the endpoints.

By Eqs.~(\ref{eq:diff}) and~(\ref{eq:Mbound}), $M(v)\le M(t)$
on $[a,t]$ and $M(v)\le1$ on $[t,V]$. Integrating
Eq.~(\ref{eq:entropyDerivative}) over these intervals gives
\begin{equation}
\begin{aligned}
&H(t)+H(V)-2H(a)\\
&\quad=2[H(t)-H(a)]+H(V)-H(t)\\
&\quad=\int_a^t M(v)\,dv+\frac12\int_t^V M(v)\,dv\\
&\quad\leq(t-a)M(t)+\frac{V-t}{2}\\
&\quad=rM(t)+\frac s2.
\end{aligned}
\label{eq:entropyIncrement}
\end{equation}
We have thus shown that $A_\ell\le2\log 2$ and
$B_\ell\le rM(t)+s/2$. By the identity following
Eq.~(\ref{eq:LCtwolog}), the left-hand side of
Eq.~(\ref{eq:LCrest}) is bounded above by
\[
 -M(a)+\frac{2\log 2+rM(t)+s/2}{r}
 =M(t)-M(a)+\frac{s/2+2\log 2}{r}.
\]
This proves Lemma~\ref{lem:rest}. Substitution of
Eq.~(\ref{eq:entropyIncrement}) into Eq.~(\ref{eq:LCsecond})
also gives the uniform bound in Eq.~(\ref{eq:LCbound}).\fin

\section{Conclusion}

We have proved that an Ising spin glass with long-range interactions
on $\mathbb Z^d$ exhibits long-range spin-glass order in zero
external field at all sufficiently low temperatures. The couplings
are independent centered Gaussian random variables with variance
$|x-y|^{-\alpha}$. The result holds for every integer $d\ge1$
and every $\alpha$ satisfying $d<\alpha<2d$. In fact,
Eq.~(\ref{eq:final}) shows that the disorder-averaged second
moment of the overlap tends to one as the temperature decreases
to zero, uniformly in the volume.

In adapting Dyson's argument to spin glasses, we had to control
cancellations between block overlaps of opposite signs. We did so
by expressing the product of two block overlaps as an inner product
and bounding its expected negative part. A suitable choice of
scales makes the resulting bounds summable.

The overlap bound also answers a question posed by
Panchenko~\cite{Panchenko2007} in connection with Talagrand's
positivity principle. A linear Gaussian perturbation alone
suffices to make the expected negative part of the overlap
arbitrarily small, uniformly in the dimension of the vector
space and in the choice of the reference measure.

Our argument does not settle the case $\alpha\ge2d$.
For fixed $p'-p$, Eq.~(\ref{eq:V}) shows that the variance
of the Gaussian perturbation extracted from the couplings
between blocks is proportional to $2^{(2d-\alpha)p}$.
At $\alpha=2d$, increasing both levels by the same amount leaves
this variance unchanged. For $\alpha>2d$, the variance decreases
as the block size increases.

In one dimension, van Enter and van Hemmen~\cite{vanEnterVanHemmen1985}
proved the absence of spontaneous spin-flip symmetry breaking at
finite temperature for $\alpha>2$. 
For Ising spin glasses with short-range interactions, a
finite-temperature spin-glass phase is expected to be absent in
one and two dimensions but present in three or more dimensions.
How this dependence on dimension emerges as $\alpha$ increases
is an important question.

Although we have established long-range spin-glass order for
$d<\alpha<2d$, our result does not determine the form of the
overlap distribution.
In particular, for a given $d$ and $\alpha$ in this range,
it remains an open question whether the droplet picture or
the RSB picture describes the low-temperature phase.

\section*{Note added}

After posting the first version of this manuscript, we
became aware of independent work by Franz~\cite{Franz2026},
who also proved the existence of a spin-glass phase in
the one-dimensional long-range Ising spin glass for
$1<\alpha<2$.
For $1<\alpha\leq 4/3+\varepsilon$, with some
$\varepsilon>0$, he further obtained rigorous results on
replica symmetry breaking.
In particular, he proved that the magnitude of the overlap
exhibits nonvanishing fluctuations at low temperatures
in zero field.
He also established a spin-glass transition in a Gaussian
random field and the non-self-averaging of the thermal
mean overlap in the low-temperature phase.

\section*{Statements and Declarations}

\noindent\textbf{Competing interests.}
The authors declare no competing interests.

\medskip

\noindent\textbf{Data availability.}
No datasets were generated or analyzed during the
current study.

\section*{Methods: Use of generative-AI tools}\label{sec:methods}

The authors made extensive use of GPT-6.3 Astra (OpenAI) as a
research assistant for the analytical calculations reported in
this work. The authors formulated the physical questions,
developed a detailed strategy for the analysis, and specified
the calculations to be performed. Under detailed instructions
from the authors, GPT-6.3 Astra was used primarily for analytical
derivations, including the adaptation of Dyson's
argument~\cite{Dyson1969} to the present model.

The authors independently examined and verified each step of
the AI-generated derivations. Whenever potential errors or
inconsistencies were identified, the authors instructed
GPT-6.3 Astra to revise the calculations and subsequently
verified the revised derivations. This process was repeated
throughout the analysis.

The authors made all decisions regarding the physical approach,
the acceptance or rejection of AI-generated results, and the
interpretation of those results. They take full responsibility
for the scientific content of this work.

\begin{acknowledgments}
M. Okuyama was supported by JST BOOST (Grant No. JPMJBY24B6) and JSPS KAKENHI (Grant No. 24K16973). M. Ohzeki was supported by the Cross-ministerial Strategic Innovation Promotion Program (SIP) of the Cabinet Office, Japan (Grant No. 23836436).

\end{acknowledgments}

\bibliography{references}
\end{document}